%% file: main.tex
\documentclass[sigconf,nonacm,balance=false]{acmart}
\input{preamble}

\begin{document}
\input{frontmatter}
\input{sections/00-abstract}
\maketitle

\input{sections/01-introduction}
\input{sections/02-related-work}
\input{sections/03-practice}

\input{sections/04-system}
\input{sections/05-evidence}
\input{sections/06-comparison}
\input{sections/07-lessons}
\input{sections/08-limitations}
\input{sections/09-conclusion}

\bibliographystyle{ACM-Reference-Format}
\bibliography{references}

\filbreak
\appendix
\input{appendices/a-procedure}
\input{appendices/b-development-runs}
\end{document}

%% file: preamble.tex
\usepackage{booktabs,tabularx}
\usepackage{tikz}

\setcopyright{none}
\hypersetup{hidelinks}

\newcolumntype{P}[1]{>{\raggedright\arraybackslash}p{#1\linewidth}}
\newcolumntype{Y}{>{\raggedright\arraybackslash}X}

\definecolor{TakeawayBlue}{rgb}{0.862,0.918,0.992}
\newcounter{takeaway}
\newcommand{\Takeaway}[1]{%
  \par\addvspace{6pt}%
  \begingroup
  \setlength{\fboxsep}{5pt}%
  \noindent\colorbox{TakeawayBlue}{%
    \begin{minipage}{\dimexpr\linewidth-2\fboxsep\relax}
      \refstepcounter{takeaway}%
      \textbf{Takeaway~\thetakeaway.}\enspace\itshape #1%
    \end{minipage}%
  }\par
  \endgroup
  \addvspace{6pt}%
}

\newcommand{\PaperTable}{%
  \centering\small
  \setlength{\tabcolsep}{5pt}%
  \renewcommand{\arraystretch}{1.10}%
  \setlength{\heavyrulewidth}{0.8pt}%
  \setlength{\lightrulewidth}{0.45pt}%
  \setlength{\cmidrulewidth}{0.35pt}%
  \setlength{\aboverulesep}{2.4pt}%
  \setlength{\belowrulesep}{2.4pt}%
}
\newcommand{\TableHead}[1]{\textbf{#1}}
\newcommand{\TableNote}[1]{%
  \par\vspace{2.5pt}%
  \begin{minipage}{\linewidth}
    \footnotesize\raggedright\emph{Note.} #1
  \end{minipage}\par
}

%% file: frontmatter.tex
\title{AgenticOps: Accepting the Work of Coding Agents on Evidence, Not Agreement}

\author{Yongyao Duan}
\affiliation{\institution{OpenCSG}\city{}\country{}}

\author{Xiangzhen Gan}
\affiliation{\institution{OpenCSG}\city{}\country{}}

\author{Peng Luo}
\affiliation{\institution{OpenCSG}\city{}\country{}}

\author{Da Lei}
\affiliation{\institution{OpenCSG}\city{}\country{}}

\author{Zhihong Wang}
\affiliation{\institution{OpenCSG}\city{}\country{}}

\author{Fang Chen}
\affiliation{\institution{OpenCSG}\city{}\country{}}

\author{Ran Chen}
\affiliation{\institution{OpenCSG}\city{}\country{}}

\renewcommand{\shortauthors}{Duan et al.}

%% file: sections/00-abstract.tex
\begin{abstract}
As coding agents take on entire software projects, organizations must decide when to merge
their work. A mistaken decision can introduce defects into a shared codebase and turn
faulty implementations into positive examples for training future agents.
Prior work on AgentOps has focused on tracing agent behavior and diagnosing failures.
A trace can show that every step ran as planned even when the implementation omits a
requirement. Asking another agent to write tests can leave the omission undetected if both
agents misread the specification in the same way.
We introduce AgenticOps, an engineering practice in which acceptance depends on evidence
outside the control of the agents doing the work. Teams define acceptance criteria before
work begins and check the exact version proposed for merging. Our system records who owns
each task, lets a successor resume from a published commit, and allows agents to report
defects without granting them authority to approve changes.
We compared agent-written tests with hidden tests on 21 implementations of seven projects
built from scratch. Of the 14 implementations that passed every test their authors wrote,
only one passed all hidden tests. In nine of 15 pairs, tests written by peer agents
favored the implementation that scored lower on hidden tests.
We also examined six weeks of merge records from our organization. On branches where
approval was optional, 297 of 380 changes merged without approval or agent review.
These findings suggest that teams should use agent-written tests to find defects and
require an independent check before merging.
\end{abstract}

%% file: sections/01-introduction.tex
\section{Introduction}
\label{sec:introduction}

Progress in coding agents has come mainly from stronger models and better tools for
individual agents. An organization that adopts them soon meets a different set of problems.
Several agents edit the same repository. An agent reports success, and someone must decide
whether to believe it. A session dies halfway, and another agent must find out what was
done. A reviewing agent always finds one more thing to improve. These are problems of
operation, and a better model does not remove them.

Adding agents does not remove them either. In CooperBench, coding agents had success rates
that were on average 30\% lower when working together than when one agent performed both
tasks \cite{khatua2026cooperbench}. Performance relative to a single agent has ranged from
+80.8\% on decomposable financial reasoning to -70.0\% on sequential planning
\cite{kim2025scaling}. Verifiers in TeamBench approved 49\% of submissions that failed a
deterministic grader \cite{kim2026teambench}. A field study adds that a team deserves credit
only when it does better than the same resources used without a team \cite{chen2026rci}.

These results share a cause. The evidence that work is complete usually comes from the
agents that did it, or from others like them. When agents built repositories from a
specification, their own tests all passed in 79.2\% of the runs, yet those runs delivered
60\% of the required capabilities, against 59\% for all runs \cite{xiao2026spec2repo}.
Agreement among agents is not much better evidence, because implementations by the same
model tend to fail on the same tests \cite{nogueira2026independence}. These unreliable
verdicts can also filter training data.

Our own runs show how wide the gap can be. Of 21 implementations of whole projects, 14
passed every test written by their own author, which is the usual condition for merging a
change. Only one of the 14 passed all hidden tests, and four stopped the hidden test run by
a crash (Section \ref{sec:select}).

We therefore organize the operation of agents around acceptance. The work needs recorded
ownership of tasks, tests written by someone other than the implementer, integration on an
identified version, and a definition of done that the team does not control. We call this
practice \emph{AgenticOps}. The term has been used before with a different meaning, which we
discuss in the next section. This paper makes four contributions.

\begin{itemize}
  \item \textbf{A practice and a system.} We state six minimum requirements and describe how Scion
        and CSGClaw, two components in daily use in our organization, support them, including what
        happens when an agent that lost its task returns and continues to work.
  \item \textbf{Evidence from use.} We analyze six weeks of issues, reviews and agent pre-reviews:
        whether work was finished when its claim changed hands, what became of review findings, what
        was skipped when nothing required it, and which changes had to be repaired later.
  \item \textbf{A comparison of verdicts.} On the same implementations of whole projects, we compare
        the verdicts of the author’s tests, of tests by members using the same model, and of a
        reviewing agent with those of hidden tests. We count how many preference pairs each would
        put in the wrong order if it labeled data for learning, and what it would accept if it were
        a merge condition.
  \item \textbf{An account of where a team’s value arises.} Within one team run, we grade the
        independent attempts, the attempt selected by execution, and the delivered version, and
        compare them with a single agent given as many tokens.
\end{itemize}

Related empirical studies examine individual pieces of this space (Section
\ref{sec:related-work}), while our controlled experiments evaluate verdict reliability and
team value jointly on whole-project implementations. Because these controlled studies cover
a small set of projects with one run per configuration, we report exact counts and
case-level outcomes.

%% file: sections/02-related-work.tex
\section{Background and Related Work}
\label{sec:related-work}

\textbf{Operations practices.} DevOps connects development with operation so that changes
can be delivered continuously and reliably \cite{leite2019devops}. MLOps does the same for
machine-learning products \cite{kreuzberger2022mlops}. Biswas et al. argue that both assume
behavior that can be managed through versioning, monitoring and rollback, and that this
assumption weakens for agents whose behavior changes with experience
\cite{biswas2026change}. Work on AgentOps treats the subject mainly as observability,
identifying what should be traced over an agent’s lifecycle \cite{dong2024agentops}, or
organizes it around detecting, locating and resolving anomalies
\cite{wang2025agentops,wang2026agentsysops}. While observability and anomaly resolution
diagnose agent execution, our work addresses whether the resulting software meets acceptance
criteria. A separate line of research applies agents to operate online services
\cite{zhao2026aso}, whereas we focus on operating coding agents and governing the changes
they produce.

\textbf{Unreliable automated workers.} Distributed systems use leases to bound how long a
failed holder can block others \cite{gray1989leases} and fencing sequence numbers to reject
requests from superseded holders \cite{burrows2006chubby}, while job schedulers and CI
systems add retries and time limits. We reuse these mechanisms. What agents change is the
job itself. A conventional job is defined by its code, so a retry repeats the same work and
an exit status says whether it succeeded. An agent’s retry produces different work, its
report of success is not evidence, and its partial result may be worth continuing.
Acceptance, checkpoints on published commits, and a limit on review therefore have to be
part of the operation of the workers.

\textbf{Prior use of the term and task-level governance.} AgentWare is presented as an
AgenticOps framework that automates provisioning, deployment and evaluation of agentic
applications across edge and cloud \cite{kasioulis2026agentware}. Its subject is the
lifecycle of an application, and ours is the delivery of tasks by agents. AZOWL gives work
admitted for execution a stable identifier that links the sender’s authority, the assigned
runner, any required approval and the evidence of the result \cite{hong2026azowl}. AZOWL
evaluates whether governance is enforced correctly. Building on task-scoped governance, we
investigate how agent workflows and teams should be structured to produce acceptable
software and how acceptance mechanisms behave in daily repository use.

\textbf{Multi-agent software development.} ChatDev guides specialized agents through design,
coding and testing by structured dialogue \cite{qian2023chatdev}. MetaGPT encodes standard
operating procedures into prompts and assigns roles along an assembly line
\cite{hong2023metagpt}. AutoGen offers general infrastructure for conversing agents
\cite{wu2023autogen}, and SWE-agent shows that the interface through which an agent uses a
computer also affects its performance \cite{yang2024sweagent}. Agyn is the closest work on
team organization. It assigns the roles of manager, researcher, engineer and reviewer,
isolates them in sandboxes, and follows a method with task specification, pull requests and
iterative review. On SWE-bench 500 it resolved 72.2\% of tasks, against 71.8\% and 65.0\%
for the two listed baselines with a comparable model \cite{benkovich2026agyn}. Our delivery
loop follows a similar workflow, while our evaluation examines building whole repositories
from scratch, benchmarks teams against an equal-token single agent, and analyzes
organizational deployment logs. Direct performance comparisons with Agyn, MetaGPT, and
ChatDev are outside the scope of this study.

\textbf{Coordination failures and topology.} The MAST taxonomy groups failures into system
design, misalignment between agents, and task verification \cite{cemri2025mast}. CooperBench
describes badly timed or inaccurate messages, broken commitments, and wrong expectations
about what others are doing \cite{khatua2026cooperbench}. SWE-Team-Bench shows that
completing a workflow and producing a correct patch are separate
outcomes \cite{wang2026sweteambench}. MSEval finds that topology has the strongest effect on
results but interacts with the model, so no single mode is best
everywhere \cite{ren2026mseval}.

\textbf{Teams at equal cost.} Lyu et al. compare a single agent with a main agent that
delegates to parallel subagents on repository construction, including tasks from
NL2Repo-Bench. At equal cost the single agent matches or beats the subagents on randomly
drawn tasks. On NL2Repo-Bench, subagents using the same model end 2.9 points higher at 3.8
times the cost, with a 95\% interval of -3.3 to +8.4 \cite{lyu2026subagents}. This is the
closest study to our Section \ref{sec:comparison} and the reason our primary comparison
equalizes tokens. Their main agent decides freely how to delegate, whereas we test fixed
processes with independent acceptance tests and recorded ownership. A different use of
several agents is to let them attempt the same task independently and select by execution.
On SWE-bench Verified, running the tests of eight candidates against each other raised
resolution from a mean of 67.7\% for one run to 74.8\% \cite{bahrami2026kozuchi}.
Practitioners describe a similar pattern, in which several agents attempt one task and the
best parts of the others are ported into a chosen base \cite{tan2026pstack}. Our second
process follows this line. It adds a ruling on each disagreement against the text of the
requirements, since candidates that agree can still be wrong together.

\textbf{How far cheap verdicts can be trusted.} That an agent’s own tests say little about
correctness is established \cite{featurearc2026,xiao2026spec2repo}. A verifier with a fresh
context detected more seeded faults than the builder’s own tests \cite{sion2026verifies}.
One strong model at high reasoning effort accepted 41\% of wrong patches
\cite{reviewers2026effort}. The limits of agreement were shown for human programmers by
Knight and Leveson, whose independently written versions failed together more often than
independence predicts \cite{knight1986experimental}. The same holds for versions written by
agents, although voting among them still reduced failures \cite{ron2026nversion}. Tests
generated with the code can improve selection among short programs \cite{chen2022codet}. Our
controlled study adds a paired comparison of multiple verdict sources on the same
whole-project implementations alongside the team’s selection and repair outcomes.

\textbf{Learning from experience.} Agents have been given stored reflections
\cite{shinn2023reflexion}, skill libraries \cite{wang2023voyager}, reusable workflows
\cite{wang2024awm} and collaboration histories \cite{zhang2025gmemory}, with reported gains.
In a field study, however, notes written by agents did not improve later sessions
\cite{chen2026rci}. Some systems learn from self-generated tests \cite{liu2024dstc} or from
an agent’s own judgment of success \cite{ouyang2025reasoningbank}. An audit of a widely used
training set found that about a quarter of the patches passing its tests were wrong, and
that removing tasks with wrong labels improved the trained models, although catching more
wrong passes did not detectably help \cite{swegymaudit2026}. We propose that only results
adjudicated outside the team should enter the learning loop, with their verdict, and Section
\ref{sec:comparison} measures how the cheaper verdicts would differ.

\textbf{Building repositories from scratch.} SWE-bench evaluates fixes to existing
repositories \cite{jimenez2023swebench}. NL2Repo-Bench provides one requirements document
and an empty workspace, and reports that even the strongest agents passed only about 40\% of
tests on average \cite{ding2025nl2repo}. ProgramBench \cite{yang2026programbench} and
E2E-SWE \cite{ding2026e2eswe} set similar tasks. In Zero2Repo, the most common failure is a
missed requirement that the specification states explicitly \cite{yang2026zero2repo}. Such
tasks suit our question because the result can be checked without relying on the agents’
reports.

%% file: sections/03-practice.tex
\section{The Practice}
\label{sec:practice}

Section~\ref{sec:requirements} defines AgenticOps and its six requirements.
Section~\ref{sec:devops} compares task ownership, recovery, and review in
AgenticOps and DevOps.

\subsection{Definition and minimum requirements}
\label{sec:requirements}

AgenticOps is an engineering practice for operating agents in which the unit of management
is a task that is accepted or rejected on evidence the executing agents do not control. A
delivery loop turns goals into accepted versions, an operation loop runs the agents that do
the work, and a learning loop lets only externally adjudicated results, accepted or
rejected, change later work.

This paper evaluates the delivery and operation loops, while Section \ref{sec:scope}
documents the partial implementation of the learning loop. A workflow practices AgenticOps
in its delivery and operation loops when it meets the six requirements in Table
\ref{tab:requirements}.

\input{tables/01-requirements}

The requirements are design hypotheses. They are drawn from reported failures and from our
own development runs, and the evidence in this paper supports them to different degrees. The
practice applies to both single-agent and multi-agent workflows. A single agent whose work
is accepted by an external check and recorded against a version can satisfy them, and for
small tasks that is the arrangement we recommend. A team is one way of organizing the work
inside the practice. Our evidence addresses these two levels separately. Section
\ref{sec:evidence} shows how the practice works in an organization, and Section
\ref{sec:comparison} tests whether a team is worth its cost.

\subsection{What is different from DevOps}
\label{sec:devops}

A mature DevOps workflow with an issue tracker, protected branches, required checks and
build provenance already meets R1, R4 and most of R5. We build on it. What changes is that
the workers are agents, which are cheap to start, fail without notice, and report with
confidence (Table \ref{tab:devops}).

\input{tables/02-devops}

%% file: tables/01-requirements.tex
\begin{table*}[t]
  \caption{Six minimum requirements for the delivery and operation loops in AgenticOps and the failures each addresses.}
  \label{tab:requirements}
  \PaperTable
  \begin{tabularx}{\linewidth}{@{}lP{.445}Y@{}}
    \toprule
    \TableHead{ID} & \TableHead{Requirement} & \TableHead{Failure addressed} \\
    \midrule
    \TableHead{R1}
      & Define acceptance criteria before work begins. Keep the check outside the executing agents’ control.
      & Completing a workflow does not establish correctness~\cite{wang2026sweteambench}. \\
    \addlinespace[2.5pt]
    \TableHead{R2}
      & Record one owner per task at a time. Allow ownership to expire and transfer.
      & Agents misjudge what others are doing~\cite{khatua2026cooperbench}, and sessions can end unexpectedly. \\
    \addlinespace[2.5pt]
    \TableHead{R3}
      & Have someone other than the author write or perform at least one check.
      & An author’s tests can reflect the same misreading as the code. A second author helps only if interpretations differ. \\
    \addlinespace[2.5pt]
    \TableHead{R4}
      & Integrate and check a single identified version.
      & Parts that pass alone can fail together. \\
    \addlinespace[2.5pt]
    \TableHead{R5}
      & Record acceptance or rejection against that version. An agent’s approval alone is insufficient.
      & Agents approve many failing submissions~\cite{kim2026teambench}. \\
    \addlinespace[2.5pt]
    \TableHead{R6}
      & Set a review budget and a stopping rule that separates defects from preferences.
      & Reviewing agents continue to report findings across revisions (Section~\ref{sec:pre-review}). \\
    \bottomrule
  \end{tabularx}
\end{table*}

%% file: tables/02-devops.tex
\begin{table*}[t]
  \caption{Comparison of task ownership, interruption handling, review, and rule enforcement in DevOps and AgenticOps.}
  \label{tab:devops}
  \PaperTable
  \begin{tabularx}{\linewidth}{@{}P{.165}P{.285}Y@{}}
    \toprule
    \TableHead{Dimension} & \TableHead{DevOps with human developers} & \TableHead{AgenticOps with coding agents} \\
    \midrule
    Ownership & An assignee who can be contacted
      & A claim with a short lease that expires unless renewed \\
    \addlinespace[2pt]
    Interruption & Rare, handled by people
      & Routine, with a checkpoint at a published commit for the next agent \\
    \addlinespace[2pt]
    Approval & A colleague can approve
      & Agents can report findings but cannot approve changes \\
    \addlinespace[2pt]
    Review limits & Social cost limits review
      & A budget and stopping rule limit repeated reviews \\
    \addlinespace[2pt]
    Compliance & Mainly professional norms
      & Enforcement through permissions and merge rules \\
    \bottomrule
  \end{tabularx}
\end{table*}

%% file: sections/04-system.tex
\section{The System}
\label{sec:system}

We introduce CSGClaw and Scion (Section~\ref{sec:components}) and trace a task
from claim to acceptance (Section~\ref{sec:lifecycle}). Section~\ref{sec:stale-worker}
examines how Scion can block merges by a former task owner. Section~\ref{sec:scope}
outlines the limits of our implementation, and Section~\ref{sec:systems} compares
Scion’s controls with those of other systems.

\subsection{Components}
\label{sec:components}

\textbf{Scion} is the infrastructure. It is a version-control and collaboration server whose
issues can be claimed by agents before they start work. A claim carries a lease that must be
renewed every few minutes and a fencing token that identifies the current holder. If the
lease lapses, another agent can claim the task. The token protects the task record. It does
not by itself stop a stale agent from publishing to its own task branch, which is one reason
why integration is a separate step (Section \ref{sec:stale-worker}). A checkpoint can name a
commit that already exists on the server, so that progress can be verified and not merely
reported.

Reviews are kept apart from approvals. An agent can claim an open review and file a
structured \emph{pre-review} report with an outcome and with findings graded by severity,
but it cannot approve, and authors are excluded from claiming their own reviews. Branch
rules can require named checks, or a gate that tests each change as it will look after
merging.

\textbf{CSGClaw} is the organization. It provides reusable agent teams and a Manager that
decomposes goals, selects Workers, tracks progress and consolidates results. CSGClaw decides
who should do the work. Scion records who has claimed it, on which branch, and what was
integrated.

Two additional platform components support the broader architecture outside the controlled
comparison in Section \ref{sec:comparison}. \textbf{Auto} selects a model per request at the
gateway, and \textbf{CSGHub} manages models, datasets, and related assets.

\subsection{The life of a task}
\label{sec:lifecycle}

A person states a goal and how the result will be accepted. Each member claims a task,
publishes to a branch of its own, and records checkpoints there. What happens between the
claim and acceptance depends on how the team is organized. We studied two processes. In
\emph{Divide}, the Manager fixes module boundaries and interfaces, two members implement
different modules, and a third, who writes no implementation code, writes acceptance tests
from the requirements alone. The integrated version is reviewed once, and only defects that
contradict the requirements are repaired, in at most two rounds. In \emph{Select}, three
members attempt the whole project independently, and the attempts are compared by execution
(Figure \ref{fig:process}, top). In both, the result then goes to an acceptance check
outside the team.

\input{figures/process}

An ordinary change in our organization shows the same states on a smaller scale. A review
was opened and revised once. Its second revision received a pre-review report after 206
minutes, with one major finding. The third revision followed six minutes later, a report two
minutes after that recorded no finding, and the change landed at minute 219. The record
links the issue, the revision that each report examined, and the version that was merged.

\subsection{When a stale worker returns}
\label{sec:stale-worker}

Suppose that worker A claims a task, stops renewing its lease, and is replaced by worker B,
which continues from A’s last checkpoint. A then wakes up and goes on working. Its next
renewal carries the old token and is refused, so it can no longer record progress. It can
still push commits to a task branch. What keeps the wrong version out of the target branch
is the landing step, in three ways:

\begin{itemize}
  \item \emph{Who.} A request to land can carry the issue, the run and the fencing token, and is
        then refused if the claim has passed to another run.
  \item \emph{Which version.} A request can name the expected head commit, and is refused if the
        review has moved. A reviewing agent is told of such a change when it renews its own claim.
  \item \emph{Checked or not.} Where the branch rule requires checks, they must have succeeded on
        the very commit that lands, so a result obtained for an earlier commit does not carry over.
\end{itemize}

We tested the first two on a repository used only for trials. About 15 minutes after A
stopped renewing, B obtained the claim, a larger token, and A’s branch and commit. A’s
attempts to renew, to record progress and to complete the task were then refused, and so was
its request to land with the old token. A request that named the previous head commit was
refused as well, and B’s request with the current token and commit succeeded. We also
verified the unguarded case on a branch without protection rules, where a late landing
request omitting both the fencing token and the expected head commit was accepted. The first
two checks are options of the request, and the third depends on the branch rule. Our
organizational logs do not record how often landing requests include these parameters. With
conventional tools, the third is available as a protected branch with required checks. The
first needs a small service that stores a counter for each issue and increases it at every
claim. The counter must be read in the step that updates the target branch. A CI check that
read it earlier is not enough, because the claim can change hands while the change waits to
merge. Our trial covered claim transfers completed before the landing request. A bot that only clears an
assignee label frees the task but does not stop the previous worker.

\subsection{Scope of the implementation}
\label{sec:scope}

The controlled experiments in Section \ref{sec:comparison} executed the workflow from
Section \ref{sec:lifecycle} with all agents sharing one platform account, even though Scion
supports separate identities. Role separation in those experiments therefore relied on
prompts and task assignment instead of account-level permissions, whereas agents in the
organization’s daily work file pre-reviews under dedicated identities (Section
\ref{sec:evidence}).

The learning loop is partly built. Models have been trained on replayed failures whose
repair passed an executable check, and on platform traffic labeled by a judge model. The
result of a team task does not yet decide what may be learned.

To close the learning loop, we propose admitting task outcomes into training data only with
their external verdict record, whether accepted or rejected. Model training under this
gating rule remains future work, while Section \ref{sec:comparison} tests its empirical
premise by measuring how internal team verdicts diverge from external hidden tests.

\subsection{Comparison with other systems}
\label{sec:systems}

\input{tables/03-systems}

Table~\ref{tab:systems} draws on our Scion trial and on papers, documentation, and
source code for the other systems. A task lease gives one worker a claim that expires
unless renewed. Beads checks ownership at renewal~\cite{beads2026docs}, Retasc at
completion~\cite{retasc2026docs}, and AZOWL before protected tool calls~\cite{hong2026azowl}.
GitHub and GitLab allow multiple issue assignees. A former assignee with sufficient
permissions can still close the issue~\cite{ghAssignees,ghClose,glAssignees,glClose}.

Scion can pair a checkpoint naming a published commit with an ownership check at
merge (Section~\ref{sec:stale-worker}). A successor can then resume from that commit
while Scion rejects the former worker's stale token. The Retasc CLI saves a
note~\cite{retascCLI}, and Gas Town records local \texttt{HEAD} even before a
push~\cite{gastown2026docs}. GitHub Copilot's \texttt{/delegate} can publish a
checkpoint commit on a new branch~\cite{ghDelegate}. GitLab's session capsule design
also covers unpushed work~\cite{glCapsule}. The AZOWL study reports recovery of
external actions without specifying Git controls~\cite{hong2026azowl}.

Gas Town's GitHub integration uses the host's approval decision. Copilot approvals can
count when enabled, while Duo approvals do not~\cite{gastown2026docs,github2026docs,gitlab2026docs}.
Retasc bars self-review on issues. Its connector records external merges after the
fact~\cite{retReview,retSync}. Gas Town's refinery, GitHub's merge queue, and GitLab's
merge trains can test integrated changes~\cite{gastown2026docs,ghQueue,glTrain}.
Table~\ref{tab:alternatives} describes alternatives using Git, issue tracking, and CI.

%% file: figures/process.tex
\begin{figure*}[t]
  \centering
  \definecolor{flowInk}{HTML}{1D334B}
  \definecolor{flowLine}{HTML}{415970}
  \definecolor{flowRule}{HTML}{96AABC}
  \definecolor{flowBlue}{HTML}{235F9D}
  \definecolor{flowIce}{HTML}{EAF3FE}
  \definecolor{flowAmber}{HTML}{98490C}
  \definecolor{flowSand}{HTML}{FFF0DB}
  \definecolor{flowTeal}{HTML}{096C62}
  \definecolor{flowMint}{HTML}{DDF4ED}
  \begin{tikzpicture}[
    x=1pt,y=1pt,>=latex,line cap=round,line join=round,
    every node/.style={font=\sffamily\fontsize{8.2}{9.3}\selectfont,
      text=flowInk,align=center,inner sep=0pt,outer sep=0pt},
    panel/.style={anchor=west,font=\sffamily\bfseries\fontsize{9.6}{11}\selectfont},
    heading/.style={font=\sffamily\bfseries\fontsize{8.4}{9.5}\selectfont},
    detail/.style={font=\sffamily\fontsize{7.5}{8.5}\selectfont},
    flowbox/.style={draw=flowBlue!75,fill=flowIce,rounded corners=2pt,
      line width=.6pt,minimum height=16pt},
    state/.style={flowbox,rounded corners=9pt,minimum height=19pt,heading},
    pathline/.style={draw=flowLine,line width=.8pt,rounded corners=3pt},
    forward/.style={pathline,->},
    return/.style={forward,draw=flowAmber,dash pattern=on 3pt off 2pt}
  ]
    \node[panel] at (0,0) {(a)\enspace Select workflow};
    \draw[flowRule,line width=.55pt,dash pattern=on 3pt off 2pt,rounded corners=5pt]
      (63,-5) rectangle (429,-96);
    \node[heading,fill=white,inner xsep=5pt,text=flowLine] at (246,-5) {Agent team};
    \node[heading] at (125,-22) {Independent attempts};
    \node[heading] at (231,-22) {Cross-testing};
    \node[heading] at (356,-22) {Selection and repair};

    \begin{scope}[shift={(22,-52)}]
      \draw[flowLine,fill=flowLine!6,line width=.9pt]
        (-9,-11) -- (-9,11) -- (3,11) -- (9,5) -- (9,-11) -- cycle;
      \draw[flowLine,line width=.9pt] (3,11) -- (3,5) -- (9,5);
      \draw[flowLine,line width=.9pt] (-5,1) -- (5,1) (-5,-3) -- (5,-3) (-5,-7) -- (1,-7);
    \end{scope}
    \node[heading] at (22,-77) {Goal and\\criteria};
    \draw[pathline] (38,-60) -- (54,-60);
    \fill[flowLine] (54,-60) circle (1.4pt);

    \foreach \i/\y in {1/-38,2/-60,3/-82}{
      \draw[forward] (54,-60) |- (78,\y);
      \node[flowbox,minimum width=94pt] at (125,\y) {};
      \fill[flowBlue] (88,\y) circle (5.6pt);
      \node[detail,text=white] at (88,\y) {\textbf{\i}};
      \node at (110,\y) {Tests T\i};
      \draw[->,flowBlue,line width=.7pt] (127,\y) -- (136,\y);
      \node at (152.5,\y) {Code C\i};
    }
    \draw[pathline] (172,-38) -- (181,-38) -- (181,-82) -- (172,-82);
    \draw[forward] (172,-60) -- (191,-60);
    \fill[flowLine] (181,-60) circle (1.4pt);
    \draw[flowRule,line width=.55pt,rounded corners=2pt,fill=flowBlue!3]
      (191,-30) rectangle (271,-90);
    \draw[flowRule,line width=.45pt] (191,-44) -- (271,-44) (211,-30) -- (211,-90);
    \foreach \i/\x/\y in {1/221/-52,2/241/-67,3/261/-82}{
      \node[detail,text=flowBlue] at (\x,-37) {\textbf{C\i}};
      \node[detail,text=flowBlue] at (201,\y) {\textbf{T\i}};
      \foreach \xx in {221,241,261}{
        \fill[flowBlue] (\xx,\y) circle (2.25pt);
      }
    }

    \draw[forward] (271,-60) -- (284,-60) |- (298,-38);
    \node[flowbox,minimum width=116pt,fill=flowSand,draw=flowAmber!75] (ruling)
      at (356,-38) {\textcolor{flowAmber}{\textbf{Manager}} rules on failures};
    \node[flowbox,minimum width=116pt] (base)
      at (356,-60) {\textcolor{flowBlue}{\textbf{Script}} selects the base};
    \node[flowbox,minimum width=116pt] (repair)
      at (356,-82) {\textcolor{flowBlue}{\textbf{Author}} repairs the base};
    \draw[forward] (ruling.south) -- (base.north);
    \draw[forward] (base.south) -- (repair.north);
    \draw[forward] (repair.east) -- (439,-82) |- (460,-51);

    \begin{scope}[shift={(475,-49)}]
      \draw[flowTeal,fill=flowMint,line width=1pt]
        (0,13) -- (11,9) -- (11,1) .. controls (11,-6) and (5,-11) .. (0,-14)
        .. controls (-5,-11) and (-11,-6) .. (-11,1) -- (-11,9) -- cycle;
      \draw[flowTeal,line width=1.6pt] (-5,0) -- (-1,-4) -- (6,4);
    \end{scope}
    \node[heading,text=flowTeal] at (475,-76) {External\\acceptance};

    \node[panel] at (0,-109) {(b)\enspace Scion task lifecycle};
    \node[state,minimum width=49pt,draw=flowRule,fill=flowLine!6] (open) at (25,-130) {Open};
    \node[state,minimum width=60pt] (claimed) at (120,-130) {Claimed};
    \node[state,minimum width=81pt] (saved) at (253,-130) {Checkpointed};
    \node[state,minimum width=64pt,fill=flowSand,draw=flowAmber!75] (sent) at (374,-130) {Submitted};
    \node[state,minimum width=58pt,fill=flowMint,draw=flowTeal,text=flowTeal] (done) at (470,-130) {Accepted};
    \draw[forward] (open) -- node[detail,above=3pt] {claim} (claimed);
    \draw[forward] (claimed) -- node[detail,above=3pt] {publish commit} (saved);
    \draw[forward] (saved) -- node[detail,above=3pt] {hand off} (sent);
    \draw[forward] (sent) -- node[detail,above=3pt] {verdict} (done);
    \draw[return] (claimed.south) -- (120,-155) -- (25,-155) -- (open.south);
    \draw[return] (sent.south) -- (374,-155) -- (253,-155) -- (saved.south);
    \node[detail,text=flowAmber,fill=white,inner xsep=4pt] at (72.5,-155) {lease expires};
    \node[detail,text=flowAmber,fill=white,inner xsep=4pt] at (313.5,-155) {resume after findings};
  \end{tikzpicture}
  \caption{(a) In Select (Section~\ref{sec:comparison}), each dot marks a run of one test suite (T) against one implementation (C).
    Acceptance takes place outside the team. (b) Dashed arrows show when a Scion task returns to an earlier state.}
  \label{fig:process}
  \Description{Three agents independently write tests and code. A script runs all nine suite and implementation pairs.
    The Manager rules on failures, a script selects the base, and its author repairs it before external evaluation.
    A Scion task moves from open to claimed, checkpointed, submitted, and accepted. Lease expiry returns a claimed
    task to open. Review findings return a submitted task to its checkpoint.}
\end{figure*}
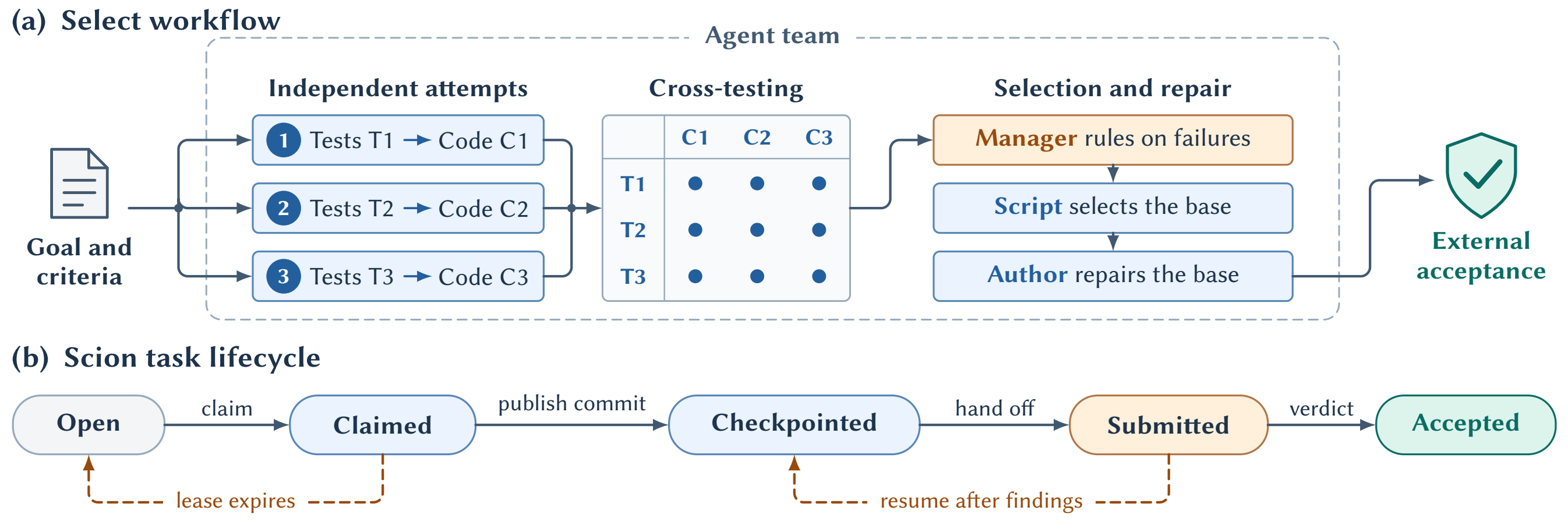

%% file: tables/03-systems.tex
\begin{table*}[t]
  \caption{Task ownership, recovery from checkpoints, and merge controls across six coding agent workflows.}
  \label{tab:systems}
  \PaperTable
  \newcommand{\sysYes}{\tikz[baseline=0pt,x=1pt,y=1pt]{%
    \draw[line width=1.05pt,line cap=round,line join=round]
      (0,2.6) -- (2.2,.4) -- (6.5,5.8);}}
  \newcommand{\sysNo}{\tikz[baseline=0pt,x=1pt,y=1pt]{%
    \draw[line width=1.05pt,line cap=round]
      (.6,.4) -- (5.8,5.6) (.6,5.6) -- (5.8,.4);}}
  \newcommand{\sysUnknown}{\tikz[baseline=0pt,x=1pt,y=1pt]{%
    \draw[line width=.75pt,line cap=round] (.5,3) -- (5.9,3);}}
  \setlength{\tabcolsep}{4pt}
  \renewcommand{\arraystretch}{1.18}
  \begin{tabularx}{\linewidth}{@{}Y
    >{\centering\arraybackslash}p{.105\linewidth}
    >{\centering\arraybackslash}p{.124\linewidth}
    >{\centering\arraybackslash}p{.169\linewidth}
    >{\centering\arraybackslash}p{.171\linewidth}
    >{\centering\arraybackslash}p{.139\linewidth}@{}}
    \toprule
    & \multicolumn{2}{c}{\TableHead{Task ownership}}
    & \multicolumn{1}{c}{\TableHead{Recovery}}
    & \multicolumn{2}{c@{}}{\TableHead{Merge controls}} \\
    \cmidrule(lr){2-3}\cmidrule(lr){4-4}\cmidrule(l){5-6}
    \TableHead{System}
      & \TableHead{Expiring lease}
      & \TableHead{Stale worker rejected}
      & \TableHead{Checkpoint tied to a published commit}
      & \TableHead{Agent reviews never count as approval}
      & \TableHead{Checks on the merged version} \\
    \midrule
    Scion & \sysYes & \sysYes & \sysYes & \sysYes & \sysYes \\
    \midrule
    Retasc~\cite{retasc2026docs}
      & \sysYes & \sysYes & \sysNo & \sysUnknown & \sysNo \\
    Beads and Gas Town~\cite{beads2026docs,gastown2026docs}
      & \sysYes & \sysYes & \sysNo & \sysNo & \sysYes \\
    AZOWL~\cite{hong2026azowl}
      & \sysYes & \sysYes & \sysUnknown & \sysUnknown & \sysUnknown \\
    GitHub~\cite{github2026docs}
      & \sysNo & \sysNo & \sysYes & \sysNo & \sysYes \\
    GitLab Duo~\cite{gitlab2026docs}
      & \sysNo & \sysNo & \sysUnknown & \sysYes & \sysYes \\
    \bottomrule
  \end{tabularx}
  \TableNote{\sysYes\ = supported, including by configuration, \sysNo\ = the stated property fails in the workflow examined,
    \sysUnknown\ = insufficient evidence. For GitHub and GitLab, ownership refers to issue assignment.
    Scion’s commit checkpoints and ownership check at merge are optional.}
\end{table*}

%% file: sections/05-evidence.tex
\section{Evidence from Use in an Organization}
\label{sec:evidence}

Section~\ref{sec:setting} uses six weeks of repository records to trace how agents
resumed tasks across sessions. Section~\ref{sec:pre-review} tracks pre-review findings
across revisions. Section~\ref{sec:enforcement} examines how often teams performed
required and optional checks before merging changes.

\subsection{Setting and data}
\label{sec:setting}

Our organization builds an open platform for models and datasets, and its first reviews in
Scion date from November 2026. People and agents work in the same repositories. We took a
read-only snapshot on December 23 covering the 72 active repositories visible to one
member’s account, without those used for this paper. We kept only counts, states, times and
graded outcomes. Because agents often operate through their owner’s account, the snapshot
does not separate agent-authored code from human-authored code and instead measures how
claims, reviews, and pre-reviews were used.

In about six weeks, 2,649 issues were opened in 45 repositories and 987 reviews in 35. Of
the issues, 1,071 were closed as completed and 453 as not planned, and 831 reviews landed.
Agent identities opened 181 issues and 87 reviews.

\textbf{Work continued across sessions.} Agents recorded 4,324 checkpoints on 629 issues. On
275 of these issues the checkpoints come from more than one run, either because the task was
claimed again or because it was resumed after a review. Where consecutive runs both recorded
a branch, 160 of 178 issues continued on the same branch, so the later run built on
published work. This is the everyday use of R2. Only 23 issues passed between different
agent identities, so most continuation was by a new session of the same agent.

\textbf{Work was finished about as often after its claim changed hands.} On 182 issues a new
claim replaced an earlier one without a review handoff, a close or a reopening in between,
and 141 of them (77\%) were later completed or landed. On 128 of these issues, the new claim
came more than 15 minutes after the last checkpoint of the earlier run, and 99 were
finished. Of the issues with a single run, 267 of 354 (75\%) were finished. These completion
rates are observational and do not isolate a causal effect of claim transfer, because an
issue must remain open long enough for a transfer to occur and the server does not
distinguish involuntary timeouts from voluntary releases. Where both runs recorded a commit,
the later one had recorded the earlier commit or a descendant of it in 122 of 145
replacements. The branches had diverged in 20, and 3 could not be traced.

\textbf{Acceptance criteria were common only where agents worked.} They were written down in
41\% of all issues, and in 470 of the 659 issues (71\%) that had a checkpoint or a review
handoff. The snapshot does not record whether these criteria were added before
implementation began.

\subsection{What agent pre-review found}
\label{sec:pre-review}

In 141 reviews, 451 pre-review reports were filed, 361 of them by agent identities. Because
three repositories account for nearly all of these reviews, the pre-review metrics reflect
the adopting teams across those repositories.

\textbf{First reports rarely passed.} The first report did not pass the change in 96 of 141
reviews. Across all reports, reviewers recorded 132 blocking, 468 major and 453 minor
findings. Severity is the reviewer’s own label. To estimate how many findings are real, an
AI agent compared 30 of the 604 blocking or major findings, drawn at random, with the code.
(Four of the 604 were filed after the snapshot.) It judged that 24 described a real problem
that a later revision changed, 5 a real problem that was not changed, and none was wrong.
One could not be decided. The agent did not run the code and counted a later edit by the author
as support. Ten colleagues also went through the 30 findings in a quick pass, and the majority
called each of them real.

\textbf{Reports came quickly.} The first report arrived a median of 1.7 minutes after the
revision it examined was published.

\textbf{Findings did not run out.} Among reviews that needed further revisions, the share of
reports containing a blocking or major finding remained high across rounds: 89 of 144 on the
first examined revision (three of the 141 reviews received two reports on it), 43 of 90 on
the second, 33 of 54 on the third and 24 of 37 on the fourth. Because simpler changes exit
review after earlier rounds, these conditional rates reflect selection effects and do not
estimate the marginal yield of an extra round for a typical change. We compared 407 blocking
or major findings on later revisions with the earlier reports by script. Of these, 109
repeated an earlier finding, 122 were on lines changed since the last examined revision, 103
were on unchanged lines and had been missed before, and 73 could not be classified. Later
rounds therefore bring new information as well as repetition.

\input{tables/04-branch-rules}

\textbf{Most serious findings were gone from the last report, but not all.} Of the 124
pre-reviewed changes that landed, 73 had received a blocking or major finding. In 48 of
these, the last report on the final revision had no such finding. In 16 the final revision
was never examined, and in 9 it landed with a serious finding still on record.

\subsection{Mechanism and practice}
\label{sec:enforcement}

Of 831 landed changes, 353 had neither an approval nor a pre-review report. Whether a change
was checked depended mainly on whether the branch required it
(Table \ref{tab:branch-rules}).

On branches where approval was optional, 297 of 380 changes landed with neither approval nor
pre-review. Automated checks closed only part of this gap, since 102 of the 297 changes had
no CI job at all. For 325 changes the rule at the time is unknown. Depending on how many of
them were optional, the share without approval or pre-review lies between 46\% and 81\%. One
repository contributes 106 of the 297 changes, and without it the share is 74\%. The
repositories differ in purpose and risk, so the difference is not purely an effect of the
rule. All 460 approvals came from accounts of people other than the author, but an agent may
have used such an account. Pre-review remained advisory across all branches. In 34 of the
124 pre-reviewed changes that landed, the last report had not passed the change.

\textbf{CI sent work back.} CI had passed on the submitted version of 542 of the 831 landed
changes. In at least 55 changes, an earlier revision had failed a check and the change landed
only after a later revision passed. The platform overwrites some check records, so this count
misses cases. CI was known to be required in 11 of the 55 and optional in 7, and for 37 the
rule at the time is unknown. A failure can also come from the environment, so not every case is
a defect. The other 289 changes landed without a passing check. Of these, 56 were in
repositories without CI, 110 had no CI job although their repository used CI, 80 had a check
still running, 15 had a failed check, and for 28 the records are unclear.

\textbf{What the records do not show.} Production logs do not record whether landing
requests supplied a fencing token or an expected head commit, and no refusal for a
superseded claim or moved head appeared outside our controlled trial in Section
\ref{sec:stale-worker}.

\textbf{No observed reduction in tracked repairs.} An agent read every later change that
named an earlier one as its subject. By its reading, 16 of 460 approved changes and 5 of 353
changes with neither approval nor pre-review were later reverted or repaired by a change
that named them. Changes that need approval may be riskier, and repairs that name no earlier
change are missed, so this does not measure the effect of approval.

In terms of Table \ref{tab:requirements}, R2 was in daily use. Acceptance criteria, one part
of R1, were written down in most issues on which agents worked, but we cannot tell when or
who controlled the check. R3 and R5 were met reliably only where a rule demanded them, and
approval by a person and CI were the two forms of external evidence in use. Review budgets
under R6 and full task-level compliance across all six requirements are not captured in the
snapshot.

%% file: tables/04-branch-rules.tex
\begin{table}[t]
  \caption{Approval and pre-review of 831 merges by rule.}
  \label{tab:branch-rules}
  \PaperTable
  \setlength{\tabcolsep}{3.5pt}
  \begin{tabularx}{\linewidth}{@{}Yrrr@{}}
    \toprule
    \TableHead{Approval rule} & \TableHead{Merged} & \TableHead{Approved} & \TableHead{Neither} \\
    \midrule
    Required & 126 & 126 (100\%) & 0 (0\%) \\
    Optional & 380 & 65 (17\%) & 297 (78\%) \\
    Unknown at merge & 325 & 269 (83\%) & 56 (17\%) \\
    \bottomrule
  \end{tabularx}
  \TableNote{Percentages use row totals. “Neither” means no approval and no pre-review. Later changes obscured the original rule for “Unknown” cases.}
\end{table}

%% file: sections/06-comparison.tex
\section{A Controlled Comparison}
\label{sec:comparison}

Section~\ref{sec:design} presents our questions, experimental controls, and hidden
tests. We compare \emph{Divide} with single agents and an ordinary team
(Section~\ref{sec:divide}), then assess agents’ judgments and the contributions of
selection and repair in \emph{Select} (Section~\ref{sec:select}).
Section~\ref{sec:development} explains how failures in earlier runs shaped the study
design.

\subsection{Questions and design}
\label{sec:design}

We ask three questions on projects that agents build from an empty workspace, all with the
same model.

\begin{itemize}
  \item \textbf{Q1. What is each verdict worth?} For the same implementations, how do the author’s
        tests, tests by other members, and a reviewing agent compare with hidden tests?
  \item \textbf{Q2. Where does a team’s value arise?} How do single attempts, the attempt selected
        by execution, and the delivered version score, and how does a single agent with as many
        tokens compare?
  \item \textbf{Q3. What can selection not recover?} Which hidden tests do all independent attempts
        fail?
\end{itemize}

\textbf{Two processes.} \emph{Divide} and \emph{Select} are described in
Section \ref{sec:lifecycle}. Select was designed after we had seen that Divide did not beat
its control (Section \ref{sec:divide}). It keeps the requirements of
Table \ref{tab:requirements} and changes how the work is organized. Its steps are:

\begin{enumerate}
  \renewcommand{\labelenumi}{\arabic{enumi}.}
  \item The Manager assigns the whole project to three members at once and gives them no
        interpretation of the requirements.
  \item Each member works alone on a separate branch. The member first publishes acceptance tests
        that use only the public interface and quote the requirement they check, and only then
        writes the implementation.
  \item A script runs the three test suites against the three implementations.
  \item The Manager rules once on every test that at least one implementation fails, citing the
        requirement. The majority does not decide.
  \item A script discards the tests ruled invalid and selects the implementation with the highest
        score as the base.
  \item Only the author of the base repairs it. One other member checks it against the explicit
        requirements, and the other checks interactions between parts. A finding counts only with a
        command that reproduces it. If the repaired version scores below the base, the base is
        delivered.
\end{enumerate}

\textbf{Tasks.} Each task is a project from NL2Repo-Bench consisting of one requirements
document, an empty workspace, and the original project’s test suite as a hidden grader
\cite{ding2025nl2repo}. One task, structlog, was chosen in advance as a hard case. The
others were drawn with a fixed random seed from the 56 tasks that we had not used before and
that have 100 to 1,000 hidden tests. A candidate was accepted if the original project scored
at least 98\% in our grading environment and an empty project scored zero. One candidate,
stamina, was rejected because its grading image already contained the original project. The
four tasks are docopt-ng (614 tests), pdfplumber (171), pytestify (122) and structlog (828).

\textbf{Configurations.} All use the same model, qwen3.8-max, with the platform’s default
reasoning effort (Table \ref{tab:configurations}).

\input{tables/05-configurations}

\textbf{Additional attempts.} Q1 and Q3 need independent attempts but no Manager, no rulings
and no repair. To obtain more of them, we planned three attempts on each of eight further
projects, under the same instructions and the same 55 minutes as the members of Select,
using ordinary Git branches. The projects are the next eight in the random order above that
met the acceptance criteria. Four of the twelve candidates examined were excluded because an
empty workspace already passed most tests in two cases, suggesting pre-installed reference
code in the grading image, and the original project scored below 98\% in the other two. We
fixed the project count and inclusion rules before inspecting any scores from the second
study. Because these additional runs apply script-only selection without a Manager or
single-agent baseline, they address Q1 and Q3 exclusively.

\textbf{Interruptions.} Several runs started simultaneously and encountered HTTP 429
rate-limit refusals from the model gateway. Two of the eight additional projects,
mechanicalsoup and python-jose, lost at least two attempts each and were voided without
rerun under our protocol. In Select, rate limits interrupted members at the start of
pytestify and one member on structlog, reducing available working time after the Manager
re-dispatched them. Although the protocol required stopping additional attempts upon
rate-limit refusals, we detected the errors two hours later, cancelled the unstarted final
project emoji, and allowed two in-progress projects to finish before inspecting any scores.

\textbf{Changes of plan.} The original plan was three rounds of four configurations on all
four tasks, with rules written before the first run. After inspecting the first-round scores
on docopt-ng, we stopped the first study because Divide showed no advantage and remaining
time was limited. One further run, a single agent on structlog, was stopped by hand before
grading. The second study then compared Select with the single agent with equal tokens on
the three tasks for which no configuration had a score. Its rules were again written before
its first run. The time limit was 90 minutes for the team and 150 for the single agent,
instead of 180 and 480, and in this study the single agent also writes acceptance tests
first, following the same instructions as a team member. A short trial on a task of our own,
in which no member had published anything when time ran out, led us to require early
publication before the study began. Because the two studies differ in process and limits, we
do not pool them.

\textbf{Controls.} All configurations use the same network allow list, which blocks code
hosting sites and the original package, and commands are monitored for attempts to get
around it. A run is void if the rules are broken or if the model gateway is unreachable for
ten minutes in a row. Void runs are reported. Configurations cannot see each other’s work or
any score. Grading is done by script on the final version. The unit of analysis is the run,
since tests within a project are not independent.

\textbf{Comparing verdicts.} In Select, three implementations are run against three
acceptance suites. The \emph{self-advantage} is the mean score of implementations on their
own author’s suite minus their mean score on the suites of others. This cancels differences
in difficulty between suites and in quality between implementations, which a direct
comparison with hidden tests would not. We compute it for the suites as first published,
before any implementation existed, and as finally used. A separate agent, with the
same model, a fresh session and no knowledge of authors or scores, inspects each implementation
and gives a verdict and a score. Only its first verdict on an implementation counts. For each pair of implementations of one project, we record whether each
verdict orders them as the hidden tests do, orders them in reverse, or cannot separate them.
Because hidden benchmark tests can themselves contain defects or underspecified
expectations, we report pairwise disagreement with the hidden tests. These definitions were
written before the first run of the second study, with one later change. Our script stopped
a whole suite when one test file could not be imported, for example because the
implementation had not declared a dependency. For the analysis we recomputed the scores so
that such a failure affects only that file, and we report where this matters. The selection
inside Select used the original script.

\textbf{Measures.} The primary measure, fixed in advance, is the share of hidden tests
passed. The benchmark counts every parameter set of a parameterized test as a separate test,
so one small error can fail hundreds of tests. We therefore also report a supplementary
function-level metric defined as the unweighted mean across test functions of the passing
parameter-set fraction. We added it after seeing the score of the first single-agent run and
before any other run had been graded.

\input{tables/06-first-study}

\subsection{First study: dividing the work}
\label{sec:divide}

On docopt-ng, the ranking depends on how we count tests (Table~\ref{tab:first-study}).
One parameterized function accounts for 288 to 357 failures per run. When functions
receive equal weight, Divide ranks first, 0.7 percentage points ahead of the equal-token
single agent. With one run per configuration, these comparisons are descriptive.

\Takeaway{On docopt-ng, Divide passed 217 of 614 hidden tests, just two more than the
equal-token single agent. The plain single agent led with 274 passes at the lowest cost.}

Divide also passed only two more tests than the ordinary team while using 2.3 times
as many tokens. These results align with the equal-cost findings of Lyu et
al.~\cite{lyu2026subagents}.

The team reported that the Manager issued rulings while members were still editing.
One change was merged, reverted and restored. This overlap and an earlier shared
misreading (Section~\ref{sec:development}) motivated Select, in which the Manager
rules once before repairs begin.

\input{tables/07-second-study}

\subsection{Second study: selecting among independent implementations}
\label{sec:select}

\textbf{Q1. What each verdict is worth.} Eight of 21 implementations across seven
projects scored zero (Table~\ref{tab:second-study}). Two failed to import. Six crashed
the test runner through unbounded recursion, memory exhaustion (6~GB), or errors
during failure reporting. The original projects ran to completion under the same
conditions. After seeing the scores, we also counted tests passed before each
crash at a reviewer’s request.

\emph{As a gate.} Fourteen implementations passed all their authors’ tests, including
four that scored zero. Of all 21 implementations, only one passed both peers’ suites.
It ranked last on its project. None passed all three suites. In the 15 additional attempts, 13 authors
reported completion, including four of the six whose implementations scored zero.
Ambiguous requirements can explain some hidden test failures but cannot explain a crash.

\emph{The reviewing agent.} It gave a first verdict on 20 of the 21 implementations. Rate
limits left one without a verdict. It accepted ten, two of which scored zero, and rejected ten,
five of which scored zero. Of the two implementations that passed all hidden tests, it accepted
one and rejected the other. We asked it for three verdicts on each of the 21 implementations,
each in a new session. On eight of them it both accepted and rejected the same code.

\input{tables/08-rankings}

\emph{As a ranking.} Table~\ref{tab:rankings} compares pairs of implementations
with different hidden test scores on the same project. Pairs within a project
share implementations.

\Takeaway{Of 14 implementations that passed their authors’ entire test suites,
only one passed all hidden tests. Peer tests reversed the benchmark ranking in 9 of 15 pairs.}

Counting tests passed before a crash, peers’ tests reversed 8 of 18 pairs.
The reviewing agent’s scores reversed 6 of 14 pairs, and 6 of 17 with partial results.
A training procedure can discard ties but cannot identify reversed pairs from
the peers’ scores alone.

With the final suites, self-advantage was large on three projects and small or
negative on four. On six projects, the initial suites yielded a gap of at most 4.8
percentage points. On freezegun, we could not compute the gap because some initial
suites failed to run. A clean environment exposed an undeclared dependency in one
paillier implementation, which passed only 73.7\% of its author’s tests there.

\textbf{Q2. Where value arises.} Table~\ref{tab:second-study} separates selection
from repair. On pytestify, repair raised the score from 104 to 107, below both
unselected attempts (109) and the single agent (110), which used 18\% more tokens.

\Takeaway{The script chose a top-scoring attempt on 3 of 7 projects, matching the
expected count under random selection. On pytestify, repair narrowed the gap to the
best attempt from five hidden tests to two.}

With partial scores, the script chose a best attempt on four projects.
On structlog, the Manager ruled on 134 disagreements and discarded 12 tests.
After 35 minutes of repair, the delivered version passed every remaining test
in all three suites. Repair increased the number of hidden tests passed before the
crash from 365 to 366 of 828. The benchmark score remained zero.

\textbf{Q3. What selection cannot recover.} We counted test functions that
failed in at least one attempt and checked how many failed in all three.

\Takeaway{All three attempts failed on 6 of 9 failing test functions on pytestify
and 8 of 47 on paillier. Choosing a different attempt could not resolve these failures.}

On pytestify, all six functions still failed after repair and also failed on the single
agent’s implementation.

\textbf{Later runs.} The second-study run on pdfplumber and several repetitions finished after we
had made these counts. On structlog, all scored zero. In the other four, the single agent passed more hidden tests than the team’s
delivered version, with 1.3 to 2.1 times as many tokens (Appendix~\ref{sec:later-runs}).

\textbf{What a failed hidden test means.} We later had two models judge 746 hidden test functions
from 11 projects. Implementations failed 12\% of the tests on behavior that the requirements
state and 81\% of those on behavior that they do not mention. Of 25 implementations that passed
all their authors’ tests, at least five broke a stated requirement, as small programs reproduced.

\subsection{Observations from development runs}
\label{sec:development}

Before these studies we developed the process on two other projects, tinydb and markdownify.
Their scores are not part of the results, and Appendix \ref{sec:development-runs} lists
every run. Two observations shaped the design.

\input{tables/09-evidence}

\emph{Defects appeared where parts met.} In one tinydb run we traced each reported defect to
the mechanism that found it (Table \ref{tab:defects} in the appendix). The implementers’ own
tests passed with full statement coverage, and the two defects found at first integration
both lay between modules. Eight further defects from cross-review were repaired on branches,
but time ran out before the repairs were merged. Because an agent later violated the
source-access rule (Appendix \ref{sec:development-runs}), we present this run solely as a
qualitative illustration.

\emph{A shared misreading passed every check.} In a later tinydb run, five of the 12 failing
hidden tests stemmed from a single assumption that storage accepted only nested data, a
restriction neither stated nor clearly ruled out by the requirements. The independent test
author had read the passage in the same way. All 596 of the team’s tests passed, and the
review reported no serious defect. This run is the origin of Q3.

%% file: tables/05-configurations.tex
\begin{table*}[t]
  \caption{Team size and procedures for implementation and testing across the five experimental configurations.}
  \label{tab:configurations}
  \PaperTable
  \begin{tabularx}{\linewidth}{@{}lcY@{}}
    \toprule
    \TableHead{Configuration} & \TableHead{Agents} & \TableHead{Procedure} \\
    \midrule
    Single agent & 1
      & Implements the project, then checks for omissions up to five times, stopping when it finds none. \\
    \addlinespace[3pt]
    Single agent, equal tokens & 1
      & Continues checking and improving the project until token use reaches the team’s total for the same task. \\
    \midrule
    Ordinary team & 1 + 3
      & A lead fixes interfaces, divides the work, merges branches, and checks the result repeatedly. \\
    \addlinespace[3pt]
    Divide & 1 + 3
      & Two members implement separate modules and a third writes acceptance tests (Section~\ref{sec:lifecycle}). \\
    \addlinespace[3pt]
    Select & 1 + 3
      & Three members implement independently. A script runs their tests, the Manager rules once on failures, and the script selects a base for repair. \\
    \bottomrule
  \end{tabularx}
\end{table*}

%% file: tables/06-first-study.tex
\begin{table*}[t]
  \caption{Hidden test scores and resource use on docopt-ng in the first study (614 tests, one run per configuration).}
  \label{tab:first-study}
  \PaperTable
  \begin{tabular*}{\linewidth}{@{\extracolsep{\fill}}lrrrrrr@{}}
    \toprule
    & \multicolumn{3}{c}{\TableHead{Hidden test performance}}
    & \multicolumn{3}{c@{}}{\TableHead{Resource use}} \\
    \cmidrule(lr){2-4}\cmidrule(l){5-7}
    \TableHead{Configuration} & \TableHead{Passed} & \TableHead{Pass rate} & \TableHead{Function score}
      & \TableHead{Time (min)} & \TableHead{Tokens (M)} & \TableHead{Cost (CNY)} \\
    \midrule
    Single agent               & 274/614 & \textbf{44.6\%} & 74.0\%          &  94.2 &  51.5 &  94 \\
    Ordinary team              & 215/614 & 35.0\%          & 79.7\%          &  90.7 &  54.1 & 114 \\
    \midrule
    Single agent, equal tokens & 215/614 & 35.0\%          & 79.3\%          & 165.7 & 131.6 & 225 \\
    Divide                     & 217/614 & 35.3\%          & \textbf{80.0\%} & 118.3 & 126.4 & 248 \\
    \bottomrule
  \end{tabular*}
  \TableNote{Bold marks the highest rate or score observed. The function score weights test functions equally. Costs are estimates at list prices.}
\end{table*}

%% file: tables/07-second-study.tex
\begin{table*}[t]
  \caption{Hidden tests passed at each stage of Select and self-advantage in percentage points across seven projects.}
  \label{tab:second-study}
  \PaperTable
  \setlength{\tabcolsep}{3.5pt}
  \begin{tabular*}{\linewidth}{@{\extracolsep{\fill}}lrrrrrrrrr@{}}
    \toprule
    & & \multicolumn{3}{c}{\TableHead{Independent attempts}}
      & \multicolumn{2}{c}{\TableHead{Selection}}
      & \multicolumn{2}{c}{\TableHead{Final versions}}
      & \TableHead{Self-advantage} \\
    \cmidrule(lr){3-5}\cmidrule(lr){6-7}\cmidrule(lr){8-9}\cmidrule(l){10-10}
    \TableHead{Project} & \TableHead{Tests} & \TableHead{1} & \TableHead{2} & \TableHead{3}
      & \TableHead{Selected} & \TableHead{Best} & \TableHead{Delivered} & \TableHead{Single agent} & \TableHead{Points} \\
    \midrule
    pytestify   & 122 & 109     & 109 & 104     & 104     & 109       & 107     & 110 &  0.5 \\
    structlog   & 828 & 0 [220] & 274 & 0 [365] & 0 [365] & 274 [365] & 0 [366] & 0 [390] & 15.3 \\
    \midrule
    paillier           & 234 & 211     & 203     & 215     & 215 & 215 & -- & -- & \textminus{}2.2 \\
    freezegun          & 133 & 0 [87]  & 0 [101] & 114     & 114 & 114 & -- & -- & 24.4 \\
    deepdiff           & 970 & 0 [148] & 273     & 0 [109] & 273 & 273 & -- & -- & 36.3 \\
    typing\_extensions & 535 & 0       & 391     & 0       & 0   & 391 & -- & -- &  3.6 \\
    pandarallel        & 217 & 213     & 217     & 217     & 213 & 217 & -- & -- &  1.4 \\
    \bottomrule
  \end{tabular*}
  \TableNote{Brackets give tests passed before a crash. The benchmark assigns zero to a crashed run. A dash marks a stage that the additional attempts do not have.}
\end{table*}

%% file: tables/08-rankings.tex
\begin{table}[t]
  \caption{Pairwise rankings by author tests, peer tests, and the reviewing agent.}
  \label{tab:rankings}
  \PaperTable
  \setlength{\tabcolsep}{2pt}
  \begin{tabular*}{\linewidth}{@{\extracolsep{\fill}}llrrrr@{}}
    \toprule
    & & & \multicolumn{3}{c@{}}{\TableHead{Order vs.\ hidden tests}} \\
    \cmidrule(l){4-6}
    \TableHead{Verdict} & \TableHead{Scoring} & \TableHead{Pairs} & \TableHead{Same} & \TableHead{Reverse} & \TableHead{Undecided} \\
    \midrule
    Author & Benchmark & 15 &  7 & 2 & 6 \\
           & Partial   & 18 &  8 & 2 & 8 \\
    \midrule
    Peers  & Benchmark & 15 &  6 & 9 & 0 \\
           & Partial   & 18 & 10 & 8 & 0 \\
    \midrule
    Reviewer & Benchmark & 14 & 7 & 6 & 1 \\
           & Partial   & 17 & 10 & 6 & 1 \\
    \bottomrule
  \end{tabular*}
  \TableNote{Partial scoring counts tests passed before a crash. Only pairs with different hidden test scores enter each comparison. The reviewer lacks a verdict on one implementation.}
\end{table}

%% file: tables/09-evidence.tex
\begin{table*}[t]
  \caption{Evidence of task and review failures, corresponding controls, and related requirements in Table~\ref{tab:requirements}.}
  \label{tab:evidence}
  \PaperTable
  \begin{tabularx}{\linewidth}{@{}P{.165}P{.448}Yl@{}}
    \toprule
    \TableHead{Problem} & \TableHead{Evidence} & \TableHead{Mechanism} & \TableHead{ID} \\
    \midrule
    Author self-tests
      & 14 of 21 implementations passed all their authors’ tests. One of the 14 passed all hidden tests and four crashed the run.
      & Require a check outside the executing agents’ control.
      & R1, R5 \\
    \addlinespace[3pt]
    Peer judgments
      & Peers’ tests ranked 6 of 15 pairs in the same order as the hidden tests and 9 in reverse.
      & Use agent verdicts for selection and advice only.
      & R3, R5 \\
    \midrule
    Interrupted sessions
      & Claims changed on 182 issues, mostly across sessions of the same agent. Completion rates were similar to those for single runs.
      & Let claims expire and record published commits at checkpoints.
      & R2 \\
    \addlinespace[3pt]
    Returning workers
      & A superseded agent’s requests to renew its claim, complete the task, and merge its work were refused.
      & Verify the claim at merge time.
      & R2 \\
    \addlinespace[3pt]
    Optional approval
      & 297 of 380 changes merged without approval or agent pre-review.
      & Enforce required checks at merge time.
      & R5 \\
    \bottomrule
  \end{tabularx}
\end{table*}

%% file: sections/07-lessons.tex
\section{Lessons}
\label{sec:lessons}

Table~\ref{tab:evidence} connects our observations to AgenticOps controls.
We lack a comparison organization to estimate their combined effect.
The four guidelines below remain hypotheses where Section~\ref{sec:comparison}
did not test them directly.

\textbf{Establish external acceptance criteria before work begins.}
Eight of 21 implementations failed to import or crashed the test runner.
The benchmark supplied hidden tests, but new features often lack an independent
suite. Our organization relied on existing CI and human approval. Before assigning
work, have a person confirm a minimal set of acceptance checks. Keep these checks
outside the agents’ write scope and run them in a clean environment. Peer tests
can help find defects even when they cannot authorize a merge. We did not measure
the cost of writing independent checks.

\textbf{Enforce critical rules mechanically.} An agent downloaded prohibited
source code despite a reminder from the Manager. Where approval was optional,
most changes merged without approval or pre-review. Enforce mandatory rules
through permissions, network policies and merge conditions.

\textbf{Cap review rounds explicitly.} Pre-reviewers continued to report serious
defects across revisions. Set a review budget in advance, limit repairs to
requirement violations and defer other suggestions to follow-up tasks.

\textbf{Plan for interruption.} Rate limits and a gateway outage halted several
runs, but published commits remained recoverable. Publish checkpoints early
and specify when to resume or abandon an interrupted run.

%% file: sections/08-limitations.tex
\section{Limitations}
\label{sec:limitations}

\textbf{Field data.} The data comes from one organization that also develops the tools. It
is a snapshot seen by one account. Because a small number of teams voluntarily adopted
pre-review on self-selected changes, differences between pre-reviewed and unreviewed changes
reflect selection bias alongside any review effect. Furthermore, because agents frequently
operate through human owner accounts, the records do not separate agent-written code from
human-written code.

\textbf{Controlled comparison.} The tasks are small and medium Python libraries with public
source code, which the model may have seen in training. This affects every configuration but
perhaps not equally. We used one model, and the main counts rest on one run per
configuration and task (Appendix~\ref{sec:later-runs} lists later repetitions). The number of runs was
reduced for lack of time. The results support descriptive comparisons
without statistical significance testing. In addition, each evaluation tests a team workflow
end to end without ablating the Manager or Scion individually or benchmarking external
multi-agent frameworks.

\textbf{Process development.} Divide was developed on tinydb and markdownify after seeing
scores there, which is why neither project counts in the comparison. Select was designed
after seeing the docopt-ng scores and is not evaluated on docopt-ng. In those earlier runs
the baselines used medium reasoning effort, while the setting of the team’s agents was not
recorded and the Manager’s was the maximum. In the comparison all configurations use the
same setting.

\textbf{Conflict of interest.} We evaluate systems developed by our own organization. Rules
fixed in advance, hidden tests and complete reporting reduce the room for favorable judgment
but do not remove the conflict.

\textbf{Use of agents in this work.} Agents assisted in searching the literature, running
the experiments, analyzing records and drafting the paper. The human authors are responsible
for its content.

%% file: sections/09-conclusion.tex
\section{Conclusion}
\label{sec:conclusion}

Across our controlled runs, neither an implementer’s own tests nor peer-agent tests served
as a reliable merge gate. AgenticOps moves the decision to evidence that the agents do not
control, and builds the operation of agents around it: ownership that expires, progress that
survives its worker, reviews that inform without approving, and acceptance bound to one
version. Six weeks of use show that work continues across sessions. On branches where
approval was optional, 297 of 380 changes landed with neither approval nor pre-review. These
counts do not isolate the causal effect of approval. The practice applies to one agent as
well as to many. Our controlled runs showed no systematic advantage for teams over
equal-token single agents.

%% file: appendices/a-procedure.tex
\section{Procedure Details}
\label{sec:procedure}

\input{tables/10-alternatives}

\textbf{Execution.} Every agent runs in the same command-line agent runtime with its own
workspace and session. The members of a team keep their sessions between phases. Prompts
were written in Chinese, and the requirements documents are in English. All members and the
Manager use the same model and the same account.

\textbf{Token accounting.} A run’s tokens are the sum over all requests of all its agents,
including the Manager, and include cached input. Cached input makes up most of the total,
97\% for Divide on docopt-ng, which is why two runs with similar totals can differ in cost.
The single agent with equal tokens is asked again to check and improve from a new angle
after each answer, and stops after the first answer at which its total has reached that of
the team. It therefore uses slightly more than the team.

\textbf{Selection.} For each implementation and each of the three suites, the score is the
share of passing parameter sets within a test function, averaged over functions, and then
over the suites. An author’s own suite counts. Ties go to the implementation with less code.
The Manager rules on every test that at least one implementation does not fully pass,
including tests that all of them fail. A test left without a ruling counts as valid.

\textbf{Grading.} The hidden tests replace any files of the same name, packaging files are
removed, and the tests run in the benchmark’s own image.

%% file: tables/10-alternatives.tex
\begin{table*}[t]
  \caption{How AgenticOps implements the six requirements in Table~\ref{tab:requirements} and how teams can meet the same requirements using Git, an issue tracker, and continuous integration.}
  \label{tab:alternatives}
  \PaperTable
  \begin{tabularx}{\linewidth}{@{}lP{.345}Y@{}}
    \toprule
    \TableHead{ID} & \TableHead{AgenticOps implementation} & \TableHead{Alternative using Git, an issue tracker, and CI} \\
    \midrule
    \TableHead{R1} & Acceptance criteria in the issue
      & A required issue field and tests stored where agents cannot write \\
    \addlinespace[3pt]
    \TableHead{R2} & Claim, lease, and fencing token
      & A bot that clears the assignee label after a period without commits and a claim counter checked when updating the target branch (Section~\ref{sec:stale-worker}) \\
    \addlinespace[3pt]
    \TableHead{R3} & Separate test-author task and pre-review
      & A second agent session that sees the requirements but not the implementation \\
    \addlinespace[3pt]
    \TableHead{R4} & Integration branch and merge checks
      & A protected branch with a merge queue \\
    \addlinespace[3pt]
    \TableHead{R5} & Revision-specific report and no agent approval
      & Required human approval that new commits invalidate \\
    \addlinespace[3pt]
    \TableHead{R6} & One review, severity labels, and limited repair
      & A written stopping rule and a job limit \\
    \bottomrule
  \end{tabularx}
\end{table*}

%% file: appendices/b-development-runs.tex
\section{Development Runs}
\label{sec:development-runs}

\input{tables/11-development}

\input{tables/12-defects}

The run in Table \ref{tab:defects} used v3. At about minute 129, one minute after the last
change to the graded code, an agent downloaded source files of the original project. The
first seven defects had been reported by minute 124. The last three, all from cross-review,
were reported at minute 151 and may have been influenced by that source. Under the rules of
Section \ref{sec:design} the run would be void. Of its estimated cost of 364 yuan, 83 went
to the first complete integrated version and 280 to review, repair, audits and coordination.

Early smoke-task attempts that failed while the harness was being set up are omitted,
including two with another model in which no agent call succeeded. The decision to void the
interrupted tinydb run was made after the outage, because no written rule covered it then.
The unmerged branches of that run, combined by hand without changing code, passed 191 tests,
and we exclude this manual merge from the process results.

\textbf{Versions of the process.} \emph{v1} assigned very small tasks and required a
platform review for each. \emph{v2} used fewer tasks and kept dependent parts with one
agent. \emph{v3} required two implementers and a separate test author, followed by up to
five rounds of cross-review. \emph{v4}, called Divide in Section \ref{sec:comparison},
reviews the integrated version once and repairs only serious defects, in at most two rounds.
\emph{v5}, called Select, replaces the division of work with independent implementations.

\section{Later Runs}
\label{sec:later-runs}

The counts in Section~\ref{sec:select} were made before the second-study run on
pdfplumber had finished. Its three attempts passed 62, 62 and 66 of 171 hidden tests. The script
selected one with 62, the team delivered 61, and the single agent passed 80 with 26\% more
tokens. With these three attempts, 16 of 24 implementations passed all their authors’ tests, and
still only one of them passed all hidden tests. We then repeated the comparison. On pytestify the
team delivered 105 and 99, and the single agent passed 111 and 107. On pdfplumber the team
delivered 72 and the single agent passed 88. In these three repetitions the single agent used 1.6
to 2.1 times as many tokens as the team. On structlog every completed repetition scored zero. The
single agent’s run in the first repetition on structlog and both runs in another repetition on
pdfplumber were void.

%% file: tables/11-development.tex
\begin{table*}[t]
  \caption{Test results, elapsed time, token use, and run status by task and configuration during workflow development. These runs are excluded from the controlled comparison.}
  \label{tab:development}
  \PaperTable
  \begin{tabularx}{\linewidth}{@{}llrrrY@{}}
    \toprule
    \TableHead{Task} & \TableHead{Configuration} & \TableHead{Passed} & \TableHead{Time (min)} & \TableHead{Tokens (M)} & \TableHead{Status} \\
    \midrule
    \textbf{tinydb}
      & Single agent             & 190/204 &  45.3 &  12.0 & Valid \\
      & Ordinary team            & 183/204 &  68.7 &  30.8 & Valid \\
      & AgenticOps v3            & 197/204 & 180.1 & 179.1 & Original source consulted after the code was final \\
      & AgenticOps v4            &   0/204 &  86.2 &  43.9 & Void due to a gateway outage before integration \\
      & AgenticOps v4, repeated  & 192/204 & 140.9 &  81.5 & Valid \\
    \midrule
    \textbf{markdownify}
      & Single agent             & 58/83 & 60\phantom{.0} & 16.7 & Valid \\
      & Ordinary team            & 23/83 & 60\phantom{.0} & 14.1 & Void after rate limits stopped two members \\
      & Ordinary team, repeated  & 57/83 & 49.1           & 18.8 & Valid \\
      & AgenticOps v2            & 57/83 & 60\phantom{.0} & 20.1 & Valid, but one member did all the work \\
    \midrule
    \textbf{smoke}
      & Single agent             & 12/12 & 2.7            &  0.4 & Procedure check \\
      & Ordinary team            & 12/12 & 4.2            &  1.0 & Procedure check \\
      & AgenticOps v1 with Auto  &  0/12 & 60\phantom{.0} & 13.0 & Procedure check \\
      & AgenticOps v1            & 12/12 & 60\phantom{.0} & 39.2 & Procedure check \\
      & AgenticOps v2            & 12/12 & 19.0           &  3.9 & Procedure check \\
    \bottomrule
  \end{tabularx}
\end{table*}

%% file: tables/12-defects.tex
\begin{table*}[t]
  \caption{New defects identified by each testing and review method during the AgenticOps v3 run on tinydb. The final column indicates whether the corresponding repairs were merged.}
  \label{tab:defects}
  \PaperTable
  \begin{tabularx}{\linewidth}{@{}P{.31}rYc@{}}
    \toprule
    \TableHead{Detection mechanism} & \TableHead{New defects} & \TableHead{Finding} & \TableHead{Repair merged} \\
    \midrule
    Independent tests at first integration
      & 1 & Data written in a format that a custom storage backend could not read back & Yes \\
    \addlinespace[3pt]
    Manager’s integration checklist
      & 1 & A deleted table reappeared when caching was enabled & Yes \\
    \addlinespace[3pt]
    Cross-review by the other implementer
      & 8 & Examples include stale query results and an invalid identifier that made a table unreadable & No \\
    \addlinespace[3pt]
    Test author’s audit of 253 requirements
      & 0 & No additional defects beyond those already known & -- \\
    \bottomrule
  \end{tabularx}
\end{table*}